\documentclass[conference]{IEEEtran}
\IEEEoverridecommandlockouts

\usepackage{cite}
\usepackage{amsmath,amssymb}
\usepackage{graphicx}
\usepackage{booktabs}
\usepackage{multirow}
\usepackage{url}
\usepackage[hidelinks]{hyperref}
\usepackage{xcolor}
\usepackage{tikz}
\usetikzlibrary{arrows,positioning}

\newcommand{\ci}[3]{#1~[#2,\,#3]}

\begin{document}

\title{Local LLMs for Analog Circuit Reasoning:\\
Diagnosing and Mitigating a Composition Failure}

\author{\IEEEauthorblockN{Ahmet Efe}
\IEEEauthorblockA{University of Minnesota\\
efe00002@umn.edu}}

\IEEEaftertitletext{\vspace{-0.38cm}}
\maketitle

\begin{abstract}
Small local LLMs are attractive for EDA because SPICE netlists are textual
and proprietary designs often need to remain local. Our results show a
specific composition failure: a local model can retrieve a device fact and apply a
circuit rule when that fact is stated, yet fail when it must combine the two.
In controlled DC reachability, Qwen3-8B reaches $0.924$ accuracy on
component-type retrieval and $0.987$ on rule application, but only $0.585$
when both are required. The same type-stated versus lookup gap appears on
human-written passive LTspice circuits across ten local models from six families.
We further find that ordinary SPICE names remove most of the gap, while one
level of hierarchy brings it back. Intermediate reasoning closes the gap for
Qwen3-8B and largely for other thinking-mode models, while a lightweight LoRA
trained in about one GPU-hour nearly closes it on human-written circuits.
Together, these results show that reliable local netlist reasoning depends on
how circuit facts are represented and carried into downstream reasoning.
\end{abstract}


\section{Introduction}

Recent EDA work has begun to place LLMs inside iterative analog-design
flows~\cite{adollm2024,anaflow2025}. For proprietary netlists, this creates a
practical constraint: the data may need to remain inside the design
environment~\cite{li2026sable}, while repeated model calls make latency and
cost matter. These considerations make small local LLMs, meaning models that
run on a single GPU inside the design environment, a natural target for EDA,
including domain-adapted models such as
ChipNeMo~\cite{liu2023chipnemo,chipalign2025} and fine-tuned open HDL
models~\cite{thakur2023date}. We ask what happens when such a model gets a
netlist question wrong: did it fail to find the relevant circuit fact, fail to
apply the circuit rule, or fail to combine the two---and which intervention
removes the failure, and at what cost? To answer this question cleanly, we use
circuit tasks whose correct answers can be computed exactly. A parser solves
them in milliseconds, much as simulation provides an oracle for HDL
benchmarks~\cite{verilogeval2023}. Exact answers also let us distinguish a
real improvement from answer information accidentally revealed by the prompt.

The controlled setup exposes a surprisingly specific failure. A model may
correctly identify a component as a capacitor and correctly apply the rule
that a capacitor is open at DC when the type is given directly, yet fail when
those two steps must be performed in sequence. We call this a composition
failure: the retrieved fact is not carried into the rule that follows. In the
controlled Qwen3-8B experiment, the model identifies the capacitor on $269$ of
the $270$ items whose answer that capacitor decides, but still gives the
wrong answer on most of them. A natural explanation is that the model failed to find the
needed information, but that does not hold: it can find the fact
and still fail to use it in the circuit reasoning that follows. A CAD agent
can therefore appear to parse the netlist and know the circuit rule, yet still
make the wrong downstream decision. A small sanity check shows that the task
is not uniformly difficult across models: Opus~5 answers all $48$ tested
items correctly with the type either stated or looked up at eight hops.

The effect is not limited to Qwen3-8B or to synthetic chains. We repeat the
experiment on human-written passive LTspice circuits using ten models from six
LLM families---Qwen, Llama, Mistral, OLMo, MiniCPM, and Granite---and observe
the same type-stated versus lookup gap. The experiments also reveal an
important property of ordinary SPICE netlists: standard component names expose
the device type, giving the model a shortcut that is absent in our controlled
chains. Keeping these names removes most of the gap. When the same devices are
instead represented as subcircuit instances, with the device type defined
inside the subcircuit rather than exposed by the instance name, the gap
returns. The gap is therefore closely tied to whether the model must resolve a
device fact from the netlist rather than read it directly from the name.
Whether such resolution is required depends on the representation chosen by
EDA tooling, for example whether a design is flattened or hierarchy is
preserved.

This diagnosis also changes which remedies are worth trying. If the failure
were mainly reference resolution, parser-side preprocessing should help, yet
resolving component references in advance provides little benefit. More
effective interventions instead target the handoff from retrieval to
reasoning: either make the retrieved fact explicit before the final answer or
train the model to perform that composition more reliably. This exposes a
practical trade-off between reasoning paid at each query and lightweight
adaptation paid once.

This work makes three main contributions. First, we isolate a reliability
failure in local-LLM reasoning over device-level netlists, using exact oracles
and matched controls to separate retrieving a circuit fact from using it.
Second, we show that the resulting retrieval/use gap persists across model
families and human-written passive LTspice circuits, and that SPICE naming and
hierarchy strongly affect its severity. Third, we evaluate practical
mitigations and quantify the trade-off between reasoning paid at inference
time and lightweight adaptation paid once for repeated queries. We further
test these lessons on broader circuit tasks to characterize when additional
representations help and when they do not.
\section{Related Work}

LLMs have recently been explored across analog design, circuit understanding,
and circuit representation tasks. Examples include domain-specific models and
frameworks for analog design~\cite{analogseeker2025,artisan2024}, datasets and
knowledge-graph retrieval for AMS design~\cite{amsnetkg2025}, and systems that
convert between netlists and schematics~\cite{schemato2025,sina2026}. Other
work studies how circuit representation affects LLM
performance~\cite{daescu2026representation} and benchmarks LLM capabilities
across circuit-design tasks~\cite{mmcircuiteval2025}.
NetlistBench~\cite{netlistbench2026} is particularly close to our setting: it
evaluates SPICE recognition and manipulation with a deterministic,
structure-aware oracle. We instead decompose a netlist question into finding a
circuit fact, applying a circuit rule, and combining the two, and use
controlled interventions to identify where the failure occurs.

The distinction between solving individual steps and combining them is closely
related to the compositionality gap studied by
Press et al.~\cite{press2023compositionality} and to multi-hop
reasoning~\cite{biran2024hopping,yang2024latent}. Scratchpads
let a model write down intermediate steps~\cite{nye2021scratchpads}, while
program-aided and tool-using methods offload parts of the computation to
external tools~\cite{gao2023pal,schick2023toolformer}. Our setting is
intentionally more controlled: the circuit rule and path are fixed, so we can
test whether making the retrieved circuit fact explicit recovers the final
answer.

A second line of work augments language models with structural
representations. Graph--language methods expose graph structure through
learned graph tokens, projection into the LLM embedding space, or graph
retrieval and soft prompting
~\cite{fatemi2024graphtoken,chen2024llaga,he2024gretriever}.
In EDA, learned graph representations have been used for logic-gate
circuits~\cite{deepgate2022}, analog circuit schematics~\cite{paragraph2020},
and netlists aligned with RTL and layout~\cite{nettag2025}.
CircuitFusion~\cite{circuitfusion2025} combines code, graphs, and functional
descriptions, while GE-LLM~\cite{gellm2026} combines a graph encoder with an
LLM for transistor-level circuit simulation. BRIDGES~\cite{bridges2025}
reports gains from adding graph information on RTL- and netlist-level EDA
tasks. We ask when such additional structure helps on device-level netlists,
where the text itself already exposes device values and connectivity.
\section{Experimental Design}
\label{sec:construction}

\subsection{Controlled DC-Reachability Task}

\begin{figure}[t]
\centering
\resizebox{0.94\columnwidth}{!}{
\begin{tikzpicture}[
font=\scriptsize,
node distance=2mm,
box/.style={
    draw,
    rounded corners=1.2pt,
    line width=0.45pt,
    inner sep=3pt,
    align=left
},
cond/.style={
    draw,
    rounded corners=1.2pt,
    line width=0.45pt,
    inner sep=3pt,
    align=center,
    text width=2.85cm,
    minimum height=2.15cm
},
focus/.style={
    cond,
    draw=orange!70!black,
    line width=0.8pt,
    fill=orange!6
},
arr/.style={
    ->,
    >=stealth,
    line width=0.5pt
}
]

\node[box, text width=3.70cm] (net)
{\textbf{anonymized netlist}\\[1pt]
\texttt{e17\ \ resistor\ \ 0 1 1k}\\
\texttt{e402 inductor\ \ 1 2 3m}\\
\texttt{\textcolor{orange!80!black}{\textbf{e63}}\ \ capacitor 2 3 4n}\\
\texttt{e250 resistor\ \ 3 4 2k}\\
\texttt{\ldots\ off-path components}};

\node[
    box,
    text width=5.30cm,
    right=2.5mm of net.north east,
    anchor=north west
] (path)
{\textbf{path supplied to the model}\\[2pt]
\centering
$0\,\text{--e17--}\,1\,\text{--e402--}\,2\,
\text{--}\textcolor{orange!80!black}{\mathbf{e63}}\text{--}\,3\,
\text{--e250--}\,4$\\[-1pt]
{\tiny ground \hfill probe}\\[2pt]
\raggedright
types supplied: resistor, inductor,
\textcolor{orange!80!black}{\textbf{?}}, resistor\\[1pt]
\textbf{ground truth:} conducts
$\Leftrightarrow$ no capacitor on the path};

\node[
    box,
    align=center,
    below=2.5mm of net.south west,
    anchor=north west,
    text width=9.47cm
] (shared)
{\textbf{fixed across all conditions}\\[1pt]
\textbf{stated rule:} a capacitor is an open circuit at DC and conducts nothing\\
\textbf{question:} does node 4 have a path to ground through conducting components at DC?};

\draw[arr] (net.south)  -- (net.south  |- shared.north);
\draw[arr] (path.south) -- (path.south |- shared.north);

\node[
    cond,
    below=2.5mm of shared.south west,
    anchor=north west
] (stated)
{\textbf{(a) type stated}\ \emph{ceiling}\\[3pt]
\texttt{e63 = capacitor}\\[3pt]
rule application only\\[3pt]
report the type \hfill $\mathbf{.998}$\\
answer the question \hfill $\mathbf{.987}$};

\node[
    focus,
    right=2.5mm of stated
] (lookup)
{\textbf{(b) type looked up}\ \emph{lookup}\\[3pt]
\texttt{e63 = ?}\\[3pt]
lookup, then the rule\\[3pt]
report the type \hfill $\mathbf{.924}$\\
answer the question \hfill $\mathbf{.585}$};

\node[
    cond,
    right=2.5mm of lookup
] (floor)
{\textbf{(c) no netlist}\ \emph{floor}\\[3pt]
\texttt{e63 = ?}\\[3pt]
netlist deleted\\[3pt]
report the type \hfill $\mathbf{.406}$\\
answer the question \hfill $\mathbf{.491}$};

\draw[arr] (stated.north |- shared.south) -- (stated.north);
\draw[arr] (lookup.north |- shared.south) -- (lookup.north);
\draw[arr] (floor.north  |- shared.south) -- (floor.north);

\end{tikzpicture}}
\caption{Controlled DC-reachability construction. The rule, path, and question
are fixed across the three conditions; only how one component type is
provided changes. Values are component-type and final-answer accuracies at
zero reasoning budget.}
\label{fig:overview}
\end{figure}
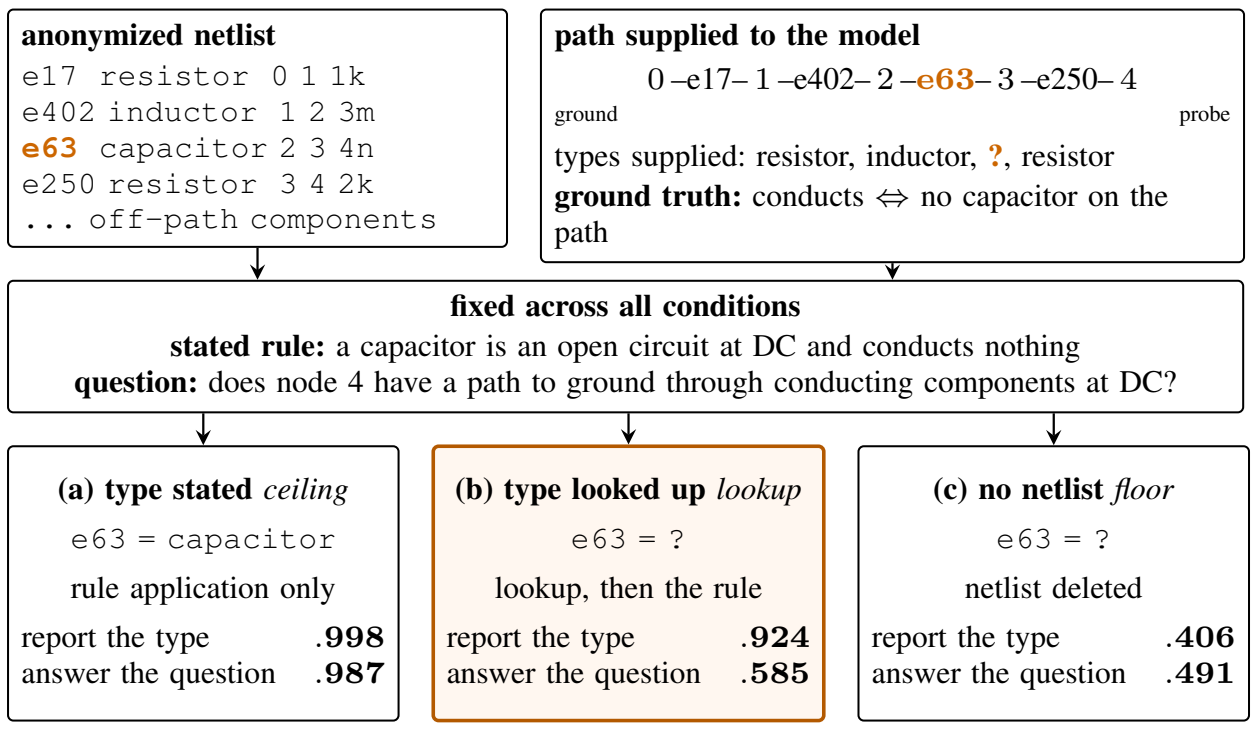

The task is DC reachability on a synthetic chain of $k$ components from
ground to a probe node. A connected instance contains only elements that
conduct at DC; a disconnected instance contains exactly one capacitor on the
path (Fig.~\ref{fig:overview}). The circuit rule is deliberately simple---a
capacitor is open at DC---so that circuit analysis does not obscure the single
required type lookup.

The prompt states the DC rule and supplies the path, including the type of
every path component except one. In the \emph{type-stated} condition, that
missing type is supplied directly, providing an empirical ceiling on rule
application. In the \emph{lookup} condition, the type is left unspecified and
must be resolved from the netlist. In the \emph{no-netlist} condition, the
component reference remains but the netlist is removed (the blanked-input
control of Frozen~\cite{tsimpoukelli2021frozen}; the floor--ceiling bracket
follows LiMBeR~\cite{merullo2023limber}). We define the \emph{gap} as the
type-stated score minus the lookup score. Because every other path type is
supplied, the netlist is required for exactly one operation: resolving one
component reference to its type.

\subsection{Exact Oracle and Leakage Controls}

A parser provides exact ground truth for every item, so all three conditions
are scored against the same deterministic oracle. A synthetic construction
can expose the label through surface features unrelated to the intended
lookup, such as component counts, value notation, index pools, emission order,
or node degree. A held-out audit across 12 families of such features gives
label-prediction accuracies of only $0.53$--$0.58$ from surface statistics
alone for the construction used here. Scripts and artifacts will be released
with the final version.

\paragraph{Netlist-deleted control}
For any intervention that adds information to the prompt, we repeat the
evaluation with the netlist removed. If that information still predicts the
labels when there is no circuit to read, the intervention is revealing the
answer rather than helping the model use the netlist. Later sections report
whether each such intervention passes or fails this control.

\subsection{Readout and Metrics}

A binary answer under greedy decoding can be affected by the model's baseline
preference for the answer tokens~\cite{holtzman2021surface}. We therefore use
the answer-position margin
$\log p(\text{yes})-\log p(\text{no})$ as the primary readout and report its
area under the receiver operating characteristic curve (AUC). Where useful, we
also report accuracy by thresholding this margin at zero. Unless stated
otherwise, reported intervals are seed-level $95\%$ confidence intervals, and
experiments use Qwen3-8B. The broader task pool in
Sec.~\ref{sec:teaching} is scored by exact match instead.

With the retrieval requirement isolated to one component type, we can now
separate errors in finding that type from errors in using it.
\section{Diagnosing the Composition Failure}
\label{sec:retrieval}

\subsection{Finding the Fact Is Not Enough}

We first evaluate the controlled construction using three seeds and
$n=540$ items per condition. The three conditions differ only in
how the target component type is provided (Table~\ref{tab:fetchuse}). The
\emph{report} column measures whether the model identifies the target
component type correctly, scored over the three possible type tokens; the
\emph{answer} column measures accuracy on the DC-reachability question itself.

\begin{table}[t]
\caption{Retrieval/use gap on the controlled chain (accuracy). The first three
rows differ only in how the target component type is provided. Bold values
highlight the primary retrieval/use comparison. The final two rows are
hierarchical lookup variants discussed in Sec.~\ref{sec:naming}, where the
blocking element is defined one subcircuit level away: a capacitor
(type-stated ceiling $0.937$) or an off NMOS transistor (ceiling $0.765$).}
\label{tab:fetchuse}
\centering
\begin{tabular}{lcc}
\toprule
setting & report the type & answer the question \\
\midrule
type stated (ceiling)          & $0.998$ & $\mathbf{0.987}$ \\
type looked up (lookup)        & $\mathbf{0.924}$ & $\mathbf{0.585}$ \\
no netlist (floor)             & $0.406$ & $0.491$ \\
type in a subcircuit (lookup)  & $0.750$ & $0.522$ \\
\quad off NMOS as blocker      & $0.463$ & $0.515$ \\
\bottomrule
\end{tabular}
\end{table}

With the type stated, the model applies the DC rule at $0.987$ accuracy.
When the type must be looked up, it still reports that type correctly at
$0.924$ accuracy, but final-answer accuracy falls to $0.585$, compared with
$0.491$ when the netlist is absent. Thus, successful type retrieval does not
reliably translate into the correct downstream circuit decision. In a paired
item-wise comparison, the type-stated condition is correct while lookup is
wrong on $219$ items, versus the reverse on only $2$ items (McNemar's test).
These results use $60$ off-path distractor components in the netlist; the
type-stated minus lookup accuracy gap is
\ci{$+0.402$}{$+0.373$}{$+0.431$}, while their AUCs are $0.999$ and $0.642$,
respectively.

The failure is strongly one-sided. In the lookup condition, the model answers
that the path \emph{conducts at DC} on $91\%$ of items, giving $0.99$ accuracy
on connected items but only $0.18$ on disconnected items, compared with
$0.99$ and $0.98$, respectively, in the type-stated condition. The clearest
case is the decisive capacitor items: the model identifies the capacitor on
$269$ of $270$ items, yet still answers that the path \emph{conducts at DC} on
$82\%$ of them. On these items, the failure is therefore not in finding the
capacitor, but in using that retrieved fact to recognize that the capacitor
breaks the DC path. Making the target easier to reference does not solve the
problem. In a separate sweep, the target is referred to by component name,
edge, or ordinal; retrieval accuracy ranges from $0.989$ to $0.502$, yet
final-answer accuracy remains close to the $0.502$ no-netlist floor
($0.550$, $0.520$, and $0.506$, respectively).

\subsection{Human-Written Circuits and Multiple Models}
\label{sec:realdecks}

The controlled synthetic examples make the composition failure easy to
diagnose, but they do not establish whether the same type-stated versus lookup
gap appears in human-written netlists or across different model families. We
therefore repeat the experiment on human-written LTspice decks. From a
collection of $55{,}790$ decks~\cite{si7li_ltspice}, $943$ linear passive
circuits containing R, L, C, and independent sources meet our filtering
criteria. We sample $240$ circuits per seed, giving $492$ distinct circuits
across three seeds. Each circuit is re-rendered with anonymized component
names while preserving its original topology and values. We evaluate ten
checkpoints from six model families---Qwen, Llama, Mistral, OLMo, MiniCPM,
and Granite---with three seeds per checkpoint.\footnote{We also evaluated
OLMo-3-7B, but it answered \emph{no} on at least $95\%$ of items in both the
type-stated and lookup conditions. This near-constant behavior makes the
retrieval/use comparison uninformative, so it is excluded under a
pre-specified criterion.}

Across the ten checkpoints, in the anonymized rendering, the mean type-stated
minus lookup AUC gap is \ci{$+0.256$}{$+0.198$}{$+0.315$}. Every checkpoint
shows a positive gap, and the interval for each excludes zero; the smallest
gap is $+0.104$ for Granite-4.2-8B. The gap does not consistently decrease
with model size across the tested range from 2B to 14B parameters. The
direction of the models' answer bias also changes on these human-written
circuits: in the lookup condition, Qwen3-8B answers that the path \emph{does
not conduct} on $88\%$ of items, opposite to the bias observed on the synthetic
chains. Despite this reversal, the drop from the type-stated to the lookup
condition remains. Table~\ref{tab:hier} also includes the alternative netlist
renderings examined in Sec.~\ref{sec:naming}.\footnote{For the two
hierarchical renderings, Llama-3.2-3B answers \emph{no} on $99.7\%$ of items
in both conditions. Its values are shown in Table~\ref{tab:hier}, but it is
excluded from the two hierarchical means under the same pre-specified
criterion.}

\begin{table}[t]
\caption{Type-stated minus lookup AUC gap on human-written LTspice decks.
Results use $240$ items per seed and three seeds. For the anonymized column,
the value in parentheses is the mean over the same nine checkpoints used for
the hierarchical columns.}
\label{tab:hier}
\centering\footnotesize
\setlength{\tabcolsep}{1.0pt}
\begin{tabular}{@{}lcccc@{}}
\toprule
\shortstack{checkpoint\\{\scriptsize(example)}} &
\shortstack{real names\\{\scriptsize(\texttt{R1})}} &
\shortstack{anonymized\\{\scriptsize(\texttt{e1})}} &
\shortstack{hierarchical\\{\scriptsize(\texttt{X1}$\rightarrow$\texttt{R1})}} &
\shortstack{shared cells\\{\scriptsize(\texttt{X1,X2}$\rightarrow$\texttt{R1})}} \\
\midrule
Qwen3-8B        & $+0.063$ & $+0.343$ & $+0.330$ & $+0.427$ \\
Qwen3-14B       & $+0.042$ & $+0.210$ & $+0.258$ & $+0.323$ \\
Qwen3-4B        & $+0.088$ & $+0.302$ & $+0.257$ & $+0.208$ \\
Llama-3.1-8B    & $+0.046$ & $+0.210$ & $+0.352$ & $+0.394$ \\
Llama-3.2-3B    & $+0.076$ & $+0.396$ & $+0.197$ & $+0.164$ \\
Mistral-7B      & $+0.138$ & $+0.295$ & $+0.256$ & $+0.315$ \\
OLMo-2-7B       & $+0.156$ & $+0.240$ & $+0.306$ & $+0.278$ \\
MiniCPM5-2B     & $+0.160$ & $+0.245$ & $+0.394$ & $+0.469$ \\
Granite-4.2-8B  & $+0.009$ & $+0.104$ & $+0.224$ & $+0.348$ \\
Granite-4.2-3B  & $+0.055$ & $+0.218$ & $+0.336$ & $+0.434$ \\
\midrule
mean & $+0.083$ & $+0.256$ ($+0.241$) & $+0.301$ & $+0.355$ \\
{\scriptsize $95\%$ interval}
& {\scriptsize $[0.046,0.120]$}
& {\scriptsize $[0.198,0.315]$}
& {\scriptsize $[0.258,0.345]$}
& {\scriptsize $[0.291,0.420]$} \\
\bottomrule
\end{tabular}
\end{table}

\subsection{Device Names and Hierarchy}
\label{sec:naming}

The human-written circuit experiments above use anonymized component names.
In ordinary SPICE, primitive component names reveal the device type in their
first character: for example, \texttt{R1} is a resistor and \texttt{C1} is a
capacitor. A subcircuit instance such as \texttt{X1}, however, does not reveal
the device type directly. The model must instead follow \texttt{X1} to the
corresponding subcircuit definition, where it may find a primitive such as
\texttt{R1}, as illustrated by the hierarchical rendering in
Table~\ref{tab:hier}.

\textbf{Type-revealing SPICE names reduce most of the gap.}
Restoring ordinary SPICE names substantially reduces the retrieval/use gap.
Across the ten checkpoints, the mean type-stated minus lookup AUC gap falls
from $+0.256$ with anonymized names to
\ci{$+0.083$}{$+0.046$}{$+0.120$} with real names
(Table~\ref{tab:hier}). This corresponds to a $68\%$ reduction on average,
with reductions ranging from $35\%$ to $91\%$ across checkpoints. For
Qwen3-8B, for example, the gap falls from $+0.343$ to $+0.063$. A residual
gap remains: nine of the ten checkpoints still have intervals excluding zero,
with Granite-4.2-8B as the exception. Thus, exposing the device type directly
in the component name removes most, but not all, of the retrieval/use gap.

\textbf{Hierarchy brings the gap back.}
In the hierarchical rendering, an instance such as \texttt{X1} does not
reveal the device type. The model must follow it one level into the
subcircuit definition, where it may find a primitive such as
\texttt{R1}. On the same $240$ decks per seed, the AUC gap is
\ci{$+0.301$}{$+0.258$}{$+0.345$} across the nine included checkpoints
(Table~\ref{tab:hier}). This is substantially larger than the $+0.083$ gap
with real SPICE names and also larger than the $+0.241$ anonymized gap over
the same nine checkpoints. All nine hierarchical gaps individually have
intervals excluding zero. In the shared-cells rendering, where components
with the same type and value share one subcircuit definition, the mean gap
increases further to \ci{$+0.355$}{$+0.291$}{$+0.420$}. Thus, moving the
device type one hierarchy level away is enough to restore the retrieval/use
gap that real SPICE names largely remove.

The controlled chains show the same pattern. Moving the device type one
subcircuit level away gives an accuracy gap of
\ci{$+0.415$}{$+0.363$}{$+0.467$}
(Table~\ref{tab:fetchuse}), while the shared-cell rendering gives
\ci{$+0.431$}{$+0.379$}{$+0.484$}, compared with $+0.402$ for the anonymized
chain. The composition failure also remains: the model identifies the
capacitor on $261$ of $270$ decisive items, yet answers that the path
\emph{conducts at DC} on $86\%$ of them.

\textbf{The active-device variant shows a similar but less diagnostic pattern.}
On the chain, we replace the capacitor inside the subcircuit with an NMOS transistor whose
gate is left unconnected. The prompt states that an NMOS with no gate bias is
off and does not conduct, so the experiment tests composition of a supplied
rule rather than transistor operating-point analysis. With the type stated,
the model applies this rule correctly on $0.604$ of the decisive items,
giving an overall ceiling of $0.765$, compared with $0.937$ for the capacitor
rule. In the lookup condition, it identifies the NMOS on only $74$ of $270$
decisive items, and even on those it answers that the path \emph{conducts at
DC} on $77\%$. Overall, lookup remains near the no-netlist floor (AUC $0.533$
versus $0.507$), while the type-stated AUC is $0.915$, giving a gap of
\ci{$+0.382$}{$+0.226$}{$+0.539$} (accuracy gap
\ci{$+0.250$}{$+0.087$}{$+0.413$}).

The terminology used for the device also affects the type-stated ceiling.
With the earlier ``MOSFET'' wording, the ceiling is only $0.650$ for the
floating-gate variant and $0.600$ when the gate is tied to ground, while
lookup remains near chance in both cases (AUC gaps $+0.362$ and $+0.350$).
The grounded-gate result also shows that the gap is not specific to the
floating-gate construction. Thus, the active-device gap persists across these
variants, but its magnitude and diagnostic clarity depend on how reliably the
model retrieves the device type and applies the supplied rule. The
active-device result is therefore less diagnostic than the capacitor case,
where both steps are much more reliable in isolation.
\section{Mitigating the Composition Failure}
\label{sec:depth}

We next test three interventions: inference-time intermediate reasoning,
parser-side preprocessing, and a task-specific LoRA adapter trained once.
Any intervention that adds prompt information is also evaluated with the
netlist removed.

\begin{table*}[t]
\caption{Intermediate reasoning and the chain-trained LoRA adapter on four
evaluation sets. Gap is type-stated minus lookup in the metric shown.
\emph{Gap before/after} gives the gap without and with the intervention;
\emph{no netlist} gives the corresponding control. For the LoRA rows,
\emph{blind gap} refers to a separate control trained without the netlist.
Reasoning cost is paid at every query, whereas LoRA training is paid once.}
\label{tab:price}
\centering\footnotesize
\setlength{\tabcolsep}{3pt}
\begin{tabular}{@{}llcccl@{}}
\toprule
intervention & task (metric) & gap before & gap after & no netlist & cost \\
\midrule
reasoning, $3072$ tok. & chain (acc)
& $+0.292$
& $-0.008\,[-0.029,+0.012]$
& $0.497$
& $1.7$k tok, $14\%$ capped \\

reasoning, $3072$ tok. & LTspice decks (acc)
& $+0.143$
& $+0.004\,[-0.006,+0.014]$
& $0.499$
& $977$ tok, $1\%$ capped \\

reasoning, $3072$ tok. & hier.\ chain (acc)
& $+0.286$
& $-0.003\,[-0.046,+0.040]$
& $0.497$
& $1.6$k tok, $16\%$ capped \\

reasoning, $3072$ tok. & hier.\ decks (acc)
& $+0.289$
& $+0.006\,[-0.000,+0.011]$
& $0.500$
& $610$ tok, $0\%$ capped \\
\midrule
LoRA on the chain & chain (acc)
& $+0.420$
& $0.000$
& $0.496$, blind gap $+0.32$ (AUC)
& $1.1$ GPU-h once \\

LoRA on the chain & LTspice decks (AUC)
& $+0.362$
& $+0.007\,[-0.009,+0.023]$
& $0.53$, blind gap $+0.38$
& same \\

LoRA on the chain & hier.\ chain (AUC)
& $+0.441$
& $+0.022\,[-0.025,+0.068]$
& $0.50$
& same \\

LoRA on the chain & hier.\ decks (AUC)
& $+0.330$
& $+0.132\,[+0.076,+0.189]$
& $0.45$
& same \\
\bottomrule
\end{tabular}
\end{table*}

\subsection{Intermediate Reasoning}
\label{sec:remedy}

\begin{figure}[t]
\centering
\includegraphics[width=0.8\columnwidth]{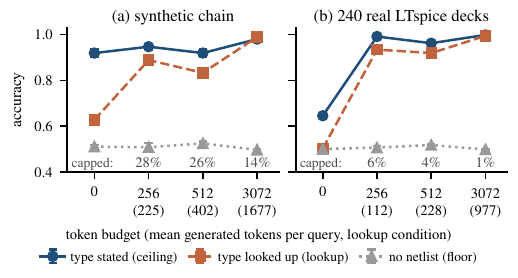}
\caption{Intermediate-reasoning cost curve for Qwen3-8B on
(a) the synthetic chain and (b) the $240$ human-written LTspice decks per
seed. Points show mean accuracy across three seeds with SEM bars (smaller
than the markers); annotations give the fraction of lookup-condition
generations that reach the token cap.}
\label{fig:costcurve}
\end{figure}

If the failure lies in the handoff from a retrieved fact to the final circuit
decision, giving the model room to make that fact explicit before answering
should help. We test this with a generate-then-commit readout: the model may
generate up to $B$ intermediate tokens before a commit cue, after which we
read $\log p(\mathrm{yes})-\log p(\mathrm{no})$.

This intervention nearly removes the gap for Qwen3-8B
(Fig.~\ref{fig:costcurve}). On chains with $k\in\{2,8\}$ and $k$ off-path
stubs, the gap falls from
\ci{$+0.292$}{$+0.182$}{$+0.401$} with no intermediate reasoning to
\ci{$-0.008$}{$-0.029$}{$+0.012$} at $3072$ tokens. Type-stated accuracy
remains $0.981$, while the no-netlist condition remains near chance at
$0.497$. The gap therefore closes without lowering the type-stated ceiling
or making the task solvable without the netlist. Even $256$ and $512$ tokens
remove most of the gap. The zero-budget value differs from
Table~\ref{tab:fetchuse} because this sweep uses a different item set and
readout.

The improvement also transfers beyond the controlled flat chain. At $3072$
tokens, the remaining accuracy gap lies between $-0.008$ and $+0.006$ across
the four flat and hierarchical chain/deck settings
(Table~\ref{tab:price}). On the human-written LTspice decks, the accuracy gap
is $+0.004$, while the AUC gap falls to
\ci{$+0.002$}{$-0.005$}{$+0.010$}; type-stated and lookup accuracies reach
$0.999$ and $0.994$. Thus, the remedy continues to work on human-written
netlists and when the required device type is one subcircuit level away.

The intermediate traces provide evidence about what changes. The first type
assigned to the target component is correct in $94\%$ of the $256$- and
$512$-token chain traces and $99\%$ of the $3072$-token deck traces,
compared with only $30$--$41\%$ when the netlist is removed. This is
consistent with intermediate reasoning helping the model make the retrieved
device fact explicit before using it in the final circuit decision, rather
than merely changing its final answer bias.

\begin{table}[t]
\caption{Intermediate reasoning across checkpoints on the human-written
LTspice decks (AUC, three seeds). Gap is type-stated minus lookup. The
$256$-token setting uses the same write-the-types instruction for all models;
the $3072$-token setting uses native thinking mode where available.
\emph{Ceiling intact} counts seeds whose type-stated accuracy remains above
$0.85$ at $3072$ tokens. $\dagger$: no native thinking mode; the plain cue is
used instead.}
\label{tab:remedy_ckpt}
\centering\footnotesize
\setlength{\tabcolsep}{2.8pt}
\begin{tabular}{@{}lcccc@{}}
\toprule
model &
\shortstack{gap\\0 tok.} &
\shortstack{gap\\256 tok.} &
\shortstack{gap\\3072 tok.} &
\shortstack{ceiling\\intact} \\
\midrule
Qwen3-8B
& $+0.356$
& $+0.041$
& $+0.002\,[-0.005,+0.010]$
& 3/3 \\

MiniCPM5-2B
& $+0.257$
& $+0.102$
& $+0.033\,[+0.017,+0.050]$
& 3/3 \\

Granite-4.2-3B
& $+0.211$
& $+0.072$
& $-0.011\,[-0.026,+0.003]$
& 3/3 \\

Granite-4.2-8B
& $+0.120$
& $+0.020$
& $+0.031\,[-0.004,+0.066]$
& 3/3 \\

Llama-3.1-8B$^\dagger$
& $+0.233$
& $+0.026$
& $-0.049\,[-0.179,+0.080]$
& 0/3 \\

Mistral-7B$^\dagger$
& $+0.277$
& $+0.197$
& $+0.208\,[+0.055,+0.360]$
& 0/3 \\

OLMo-2-7B$^\dagger$
& $+0.298$
& $+0.289$
& $+0.181\,[+0.118,+0.245]$
& 0/3 \\
\bottomrule
\end{tabular}
\end{table}

\textbf{The benefit depends on how the model uses the reasoning budget.}
At $3072$ tokens, all four checkpoints with native thinking modes reduce the
AUC gap to at most $+0.033$ while preserving the type-stated ceiling in all
three seeds (Table~\ref{tab:remedy_ckpt}). With the shorter $256$-token
write-the-types instruction, their gaps already fall to $+0.02$--$+0.10$.
The checkpoints without native thinking modes do not reliably achieve both a
small gap and an intact ceiling. Llama-3.1-8B reaches a small gap, but its
type-stated ceiling also falls, while Mistral-7B and OLMo-2-7B retain much
larger gaps and generate only $1$--$91$ intermediate tokens.

A larger token cap alone does not explain the effect. In a separate
plain-cue comparison, increasing the ``think step by step'' cap from $512$
to $3072$ tokens changes the deck gap only from $+0.043$ to $+0.047$. The
$3072$-token results above also use each model's native thinking mode and
template where available, so these experiments do not isolate the individual
contributions of reasoning mode, template, and trace length. The narrower
conclusion is that intermediate reasoning can repair the retrieval-to-use
handoff when the model produces an intermediate trace that identifies the
needed device fact; simply allowing more tokens is not sufficient.

\subsection{Parser-Side Preprocessing}
\label{sec:ladder}

If reference resolution were the main bottleneck, resolving references before
the query should improve the final answer. It does not. On the chain,
supplying resolved component names gives an AUC gain of
\ci{$+0.113$}{$-0.052$}{$+0.278$} and an accuracy gain of
\ci{$+0.001$}{$-0.012$}{$+0.014$}; supplying the node path likewise gives no
reliable AUC gain (\ci{$-0.030$}{$-0.166$}{$+0.106$}). Both interventions
remain near chance when the netlist is removed (AUC $0.500$ and $0.475$), so
they pass the netlist-deleted control but do not materially improve the
composed answer.

Supplying the component types appears much more effective, with an AUC gain of
\ci{$+0.380$}{$+0.293$}{$+0.468$}. However, the same prompt reaches AUC
$0.999$ with the netlist removed and therefore fails the control: the supplied
types reveal enough information to solve the task without reading the circuit.
Together, these results indicate that parser-side reference resolution is not
the main bottleneck. The difficulty lies in using a retrieved device fact in
the subsequent circuit reasoning, rather than in locating the referenced
component itself.

\subsection{LoRA Fine-Tuning and Transfer}
\label{sec:lorachain}

We next ask whether the retrieval-to-use behavior can be learned once rather
than induced at every query. We train rank-$16$ LoRA~\cite{hu2022lora}
adapters on the $q,k,v,o$ projections in all layers for $1500$ steps, using
$1200$ lookup-condition chain items with no parser-added type hint. Training
takes $1.1$ GPU-hours per run; we train three seeds.

On held-out chains, the adapter eliminates the measured accuracy gap: both
type-stated and lookup reach $1.000$, while the no-netlist condition remains
at $0.496$. More importantly, an adapter trained only on synthetic chains
transfers to the human-written LTspice decks. Lookup reaches AUC $0.993$
against $1.000$ with the type stated, leaving a gap of
\ci{$+0.007$}{$-0.009$}{$+0.023$}; the no-netlist AUC remains near chance at
$0.53$. The corresponding accuracy gap is
\ci{$+0.069$}{$-0.054$}{$+0.193$}. Thus, lightweight adaptation nearly
eliminates the retrieval/use gap and transfers from synthetic chains to
human-written circuits without making the task solvable when the netlist is
absent.

A blind control trained with the same procedure but without the netlist does
not reproduce the improvement. It answers \emph{yes} on $80$--$100\%$ of
chain items and $59$--$100\%$ of deck items, leaving AUC gaps of $+0.32$ and
$+0.38$, respectively. The gain therefore depends on access to the circuit
rather than on learning the answer format or label distribution alone.

The adapter also generalizes to hierarchy despite seeing no subcircuit
examples during training. It reduces the AUC gap from $+0.441$ to
\ci{$+0.022$}{$-0.025$}{$+0.068$} on the hierarchical chain and from
$+0.330$ to \ci{$+0.132$}{$+0.076$}{$+0.189$} on the hierarchical decks
(Table~\ref{tab:price}). Thus, the learned retrieval-to-use behavior transfers
to a representation not seen during training, although a residual gap remains
on human-written hierarchical decks.

The two successful remedies have different cost profiles. Intermediate
reasoning pays additional computation at every query, whereas LoRA pays a
one-time training cost. Per-budget timing on one A100 gives $0.15$, $1.7$,
$3.4$, and $13.4$\,s per query at $0$, $256$, $512$, and $3072$ tokens, so
one thousand queries at $3072$ tokens use about $3.7$ GPU-hours, well above
the $1.1$ GPU-hours needed to train the chain adapter once.
For repeated queries of a fixed type, the adaptation cost can therefore be
amortized over many uses. For new or changing query types, inference-time
reasoning avoids retraining, provided the model's type-stated ceiling remains
intact under the reasoning mode.
\section{Beyond the Diagnostic Task}
\label{sec:teaching}

The diagnostic experiments suggest a broader question: do training and added
representations help when they expose the particular circuit information a
task requires?

We first evaluate thirteen question families over generated RLC circuits,
spanning topology, poles, modal quantities, and DC quantities. Each question
has an exact answer computed from modified nodal analysis and is scored by
exact match. A separate rank-$5$ LoRA adapter, trained with the schedule of
Sec.~\ref{sec:lorachain}, raises accuracy from $0.242$ to $0.635$. A blind
control trained without the netlist reaches only $0.447$--$0.468$, near the
$0.439$ majority baseline. Most of the netlist-dependent improvement is
concentrated in topology-related questions, suggesting that much of the gain
comes from recovering and using structural information already present in the
netlist.

\begin{table}[t]
\caption{Representation experiments beyond the diagnostic task (accuracy).
A: netlist only; B: netlist plus device table; B$'$: deranged device table;
C: \textsc{mna} matrix substituted for the table. Graph results compare the
learned graph channel with a shuffled-vector control.}
\label{tab:repr}
\centering\footnotesize
\setlength{\tabcolsep}{0.8pt}
\begin{tabular}{@{}lllr@{}}
\toprule
representation & gain & control & outcome \\
\midrule
table, B$-$A
& $+0.196\,{\scriptsize[+0.136,+0.256]}$
& B$-$B$'$ $+0.194$
& table used \\
matrix, C$-$B
& $-0.190\,{\scriptsize[-0.242,-0.137]}$
& C$-$A $+0.006$
& no gain \\
graph (pool)
& $+0.009\,{\scriptsize[-0.002,+0.020]}$
& shuffle
& no clear gain \\
graph (connectivity)
& $+0.055\,{\scriptsize[+0.038,+0.071]}$
& shuffle
& selective gain \\
\bottomrule
\end{tabular}
\end{table}

We next test a small-signal cascade of one to three common-source MOSFET
stages whose device parameters are stored in a separate library. Answering the
four-option total-gain question therefore requires looking up the parameters
for each stage and combining the resulting stage gains. Adding the correct
device table improves accuracy by
\ci{$+0.196$}{$+0.136$}{$+0.256$}, while deranging the table removes almost
all of that gain (Table~\ref{tab:repr}). The model therefore uses the supplied
device information. However, an \textsc{mna} representation in which the
device parameters have already been resolved performs only $+0.006$ above the
netlist-only condition. Resolving the library lookup into a matrix therefore
does not help on this task: the model uses the parameters when they are given
as a table but not when the same information is recast as a matrix.

We also test a learned graph channel that provides an explicit circuit-graph
representation in addition to the netlist text. Across all thirteen question
families, it gives no clear overall improvement
(\ci{$+0.009$}{$-0.002$}{$+0.020$}). On the three connectivity-related
families, however, accuracy improves by
\ci{$+0.055$}{$+0.038$}{$+0.071$}, while the remaining families show no
comparable gain. The same concentration on connectivity appears in two
additional checkpoints. Together, these experiments suggest that adaptation
and added representations help selectively when they expose information a
task requires, rather than providing a general improvement in circuit
reasoning.
\section{Conclusion}

Reliable netlist reasoning requires more than retrieving the right circuit
fact and knowing the right circuit rule in isolation. Our results show that
the handoff between those two steps can itself be a distinct failure point
for local LLMs. This matters for EDA because representation choices that
preserve circuit semantics---such as device naming and hierarchy---can
substantially change whether a retrieved fact is used in the reasoning that
follows.

The experiments also suggest a practical design principle: interventions
should target the information or reasoning step that is actually failing.
Making intermediate reasoning explicit or adapting the model can repair the
retrieval-to-use handoff, while resolving references or adding more structure
need not help. For local LLMs in EDA flows, reliability therefore depends not
only on model choice, but also on how circuit information is represented,
exposed, and carried between reasoning steps.

\bibliographystyle{IEEEtran}
\bibliography{refs}

@inproceedings{tsimpoukelli2021frozen,
  title     = {Multimodal Few-Shot Learning with Frozen Language Models},
  author    = {Tsimpoukelli, Maria and Menick, Jacob and Cabi, Serkan and
               Eslami, S. M. Ali and Vinyals, Oriol and Hill, Felix},
  booktitle = {NeurIPS},
  year      = {2021},
  note      = {arXiv:2106.13884}
}

@inproceedings{merullo2023limber,
  title     = {Linearly Mapping from Image to Text Space},
  author    = {Merullo, Jack and Castricato, Louis and Eickhoff, Carsten and
               Pavlick, Ellie},
  booktitle = {ICLR},
  year      = {2023},
  note      = {arXiv:2209.15162}
}

@inproceedings{press2023compositionality,
  title     = {Measuring and Narrowing the Compositionality Gap in Language Models},
  author    = {Press, Ofir and Zhang, Muru and Min, Sewon and Schmidt, Ludwig and
               Smith, Noah A. and Lewis, Mike},
  booktitle = {Findings of EMNLP},
  year      = {2023}
}

@inproceedings{biran2024hopping,
  title     = {Hopping Too Late: Exploring the Limitations of Large Language
               Models on Multi-Hop Queries},
  author    = {Biran, Eden and Gottesman, Daniela and Yang, Sohee and
               Geva, Mor and Globerson, Amir},
  booktitle = {EMNLP},
  year      = {2024}
}

@inproceedings{yang2024latent,
  title     = {Do Large Language Models Latently Perform Multi-Hop Reasoning?},
  author    = {Yang, Sohee and Gribovskaya, Elena and Kassner, Nora and
               Geva, Mor and Riedel, Sebastian},
  booktitle = {ACL},
  year      = {2024}
}

@misc{nye2021scratchpads,
  title        = {Show Your Work: Scratchpads for Intermediate Computation
                  with Language Models},
  author       = {Nye, Maxwell and Andreassen, Anders and Gur-Ari, Guy and
                  Michalewski, Henryk and Austin, Jacob and Bieber, David and
                  Dohan, David and Lewkowycz, Aitor and Bosma, Maarten and
                  Luan, David and Sutton, Charles and Odena, Augustus},
  year         = {2021},
  eprint       = {2112.00114},
  archivePrefix = {arXiv}
}

@inproceedings{gao2023pal,
  title     = {{PAL}: Program-aided Language Models},
  author    = {Gao, Luyu and Madaan, Aman and Zhou, Shuyan and Alon, Uri and
               Liu, Pengfei and Yang, Yiming and Callan, Jamie and
               Neubig, Graham},
  booktitle = {ICML},
  year      = {2023}
}

@inproceedings{schick2023toolformer,
  title     = {Toolformer: Language Models Can Teach Themselves to Use Tools},
  author    = {Schick, Timo and Dwivedi-Yu, Jane and Dess{\`i}, Roberto and
               Raileanu, Roberta and Lomeli, Maria and Hambro, Eric and
               Zettlemoyer, Luke and Cancedda, Nicola and Scialom, Thomas},
  booktitle = {NeurIPS},
  year      = {2023}
}

@inproceedings{holtzman2021surface,
  title     = {Surface Form Competition: Why the Highest Probability Answer
               Isn't Always Right},
  author    = {Holtzman, Ari and West, Peter and Shwartz, Vered and
               Choi, Yejin and Zettlemoyer, Luke},
  booktitle = {EMNLP},
  year      = {2021}
}

@inproceedings{hu2022lora,
  title     = {{LoRA}: Low-Rank Adaptation of Large Language Models},
  author    = {Hu, Edward J. and Shen, Yelong and Wallis, Phillip and
               Allen-Zhu, Zeyuan and Li, Yuanzhi and Wang, Shean and
               Wang, Lu and Chen, Weizhu},
  booktitle = {ICLR},
  year      = {2022}
}

@misc{analogseeker2025,
  title         = {AnalogSeeker: An Open-source Foundation Language Model for
                   Analog Circuit Design},
  author        = {Chen, Zihao and Zhuang, Ji and Shen, Jinyi and Ke, Xiaoyue
                   and Yang, Xinyi and Zhou, Mingjie and Du, Zhuoyao and
                   Yan, Xu and Wu, Zhouyang and Xu, Zhenyu and
                   Huang, Jiangli and Shang, Li and Zeng, Xuan and Yang, Fan},
  year          = {2025},
  eprint        = {2508.10409v1},
  archivePrefix = {arXiv}
}

@article{daescu2026representation,
  title   = {Evaluating the Impact of Circuit Representation on
             {LLM}-Based Functional Block Recognition in Analogue Circuits},
  author  = {D{\u{a}}escu, Andrei and Guzu, Alexandru and Nicolae, Georgian
             and Dan, Claudius},
  journal = {Electronics Letters},
  volume  = {62},
  number  = {1},
  pages   = {e70512},
  year    = {2026},
  doi     = {10.1049/ell2.70512}
}

@misc{fatemi2024graphtoken,
  title         = {Let Your Graph Do the Talking: Encoding Structured Data for
                   {LLM}s},
  author        = {Perozzi, Bryan and Fatemi, Bahare and Zelle, Dustin and Tsitsulin, Anton and Kazemi, Mehran and Al-Rfou, Rami and Halcrow, Jonathan},
  year          = {2024},
  eprint        = {2402.05862},
  archivePrefix = {arXiv}
}

@inproceedings{chen2024llaga,
  title     = {{LLaGA}: Large Language and Graph Assistant},
  author    = {Chen, Runjin and Zhao, Tong and Jaiswal, Ajay Kumar and
               Shah, Neil and Wang, Zhangyang},
  booktitle = {Proceedings of the 41st International Conference on Machine Learning},
  series    = {Proceedings of Machine Learning Research},
  volume    = {235},
  pages     = {7809--7823},
  year      = {2024}
}

@inproceedings{he2024gretriever,
  title     = {G-Retriever: Retrieval-Augmented Generation for Textual Graph
               Understanding and Question Answering},
  author    = {He, Xiaoxin and Tian, Yijun and Sun, Yifei and Chawla, Nitesh V.
               and Laurent, Thomas and LeCun, Yann and Bresson, Xavier and
               Hooi, Bryan},
  booktitle = {NeurIPS},
  year      = {2024}
}

@inproceedings{circuitfusion2025,
  title     = {CircuitFusion: Multimodal Circuit Representation Learning for
               Agile Chip Design},
  author    = {Fang, Wenji and Liu, Shang and Wang, Jing and Xie, Zhiyao},
  booktitle = {ICLR},
  year      = {2025}
}

@inproceedings{nettag2025,
  title     = {NetTAG: A Multimodal RTL-and-Layout-Aligned Netlist Foundation
               Model via Text-Attributed Graph},
  author    = {Fang, Wenji and Li, Wenkai and Liu, Shang and Lu, Yao and
               Zhang, Hongce and Xie, Zhiyao},
  booktitle = {DAC},
  year      = {2025}
}

@inproceedings{bridges2025,
  title     = {{BRIDGES}: Bridging Graph Modality and Large Language Models
               within {EDA} Tasks},
  author    = {Li, Wei and Zou, Yang and Ellis, Christopher and Purdy, Ruben and
               Blanton, Shawn and Moura, Jos{\'e} M. F.},
  booktitle = {2025 IEEE International Conference on LLM-Aided Design (ICLAD)},
  pages     = {77--84},
  year      = {2025},
  doi       = {10.1109/ICLAD65226.2025.00030}
}

@inproceedings{netlistbench2026,
  title        = {{NetlistBench}: Evaluating {LLM} Reliability in {SPICE}
                  Netlist Recognition and Manipulation},
  author       = {Ma, Jiarui and Wang, Jianghan and Ma, Yuheng and Zhuang, Ziyi
                  and Liu, Xiaoguang},
  booktitle    = {MLCAD},
  year         = {2026},
  eprint       = {2608.12197},
  archivePrefix= {arXiv}
}

@misc{liu2023chipnemo,
  title         = {{ChipNeMo}: Domain-Adapted {LLMs} for Chip Design},
  author        = {Liu, Mingjie and Ene, Teodor-Dumitru and Kirby, Robert and
                   Cheng, Chris and Pinckney, Nathaniel and Liang, Rongjian and
                   Alben, Jonah and Anand, Himyanshu and others},
  year          = {2023},
  eprint        = {2311.00176},
  archivePrefix = {arXiv}
}

@misc{si7li_ltspice,
  title        = {ltspice-spice-circuits},
  author       = {{Si7li}},
  howpublished = {Hugging Face dataset
                  \url{https://huggingface.co/datasets/Si7li/ltspice-spice-circuits}},
  note         = {{MIT} licence; snapshot \texttt{2edbaf3}},
  year         = {2025}
}

@inproceedings{artisan2024,
  title     = {Artisan: Automated Operational Amplifier Design via
               Domain-specific Large Language Model},
  author    = {Chen, Zihao and Huang, Jiangli and Liu, Yiting and Yang, Fan and
               Shang, Li and Zhou, Dian and Zeng, Xuan},
  booktitle = {DAC},
  year      = {2024}
}

@inproceedings{adollm2024,
  title     = {{ADO-LLM}: Analog Design {Bayesian} Optimization with In-Context
               Learning of Large Language Models},
  author    = {Yin, Yuxuan and Wang, Yu and Xu, Boxun and Li, Peng},
  booktitle = {ICCAD},
  year      = {2024}
}

@inproceedings{anaflow2025,
  title     = {{AnaFlow}: Agentic {LLM}-based Workflow for Reasoning-Driven
               Explainable and Sample-Efficient Analog Circuit Sizing},
  author    = {Ahmadzadeh, Mohsen and Chen, Kaichang and Gielen, Georges},
  booktitle = {ICCAD},
  year      = {2025}
}

@article{amsnetkg2025,
  title   = {{AMSnet-KG}: A Netlist Dataset for {LLM}-based {AMS} Circuit
             Auto-design Using Knowledge Graph {RAG}},
  author  = {Shi, Yichen and Tao, Zhuofu and Gao, YuHao and Zhou, Tianjia and
             Chang, Cheng and Wang, Yaxin and Chen, Bingyu and Zhang, Genhao and
             Liu, Alvin and Yu, Zhiping and Lin, Ting-Jung and He, Lei},
  journal = {ACM Trans. Des. Autom. Electron. Syst.},
  volume  = {30},
  number  = {6},
  pages   = {94:1--94:37},
  year    = {2025},
  doi     = {10.1145/3736166}
}

@inproceedings{schemato2025,
  title     = {Schemato -- An {LLM} for Netlist-to-Schematic Conversion},
  author    = {Matsuo, Ryoga and Uhlich, Stefan and Venkitaraman, Arun and
               Bonetti, Andrea and Hsieh, Chia-Yu and Momeni, Ali and
               Mauch, Lukas and Capone, Augusto and Ohbuchi, Eisaku and
               Servadei, Lorenzo},
  booktitle = {2025 ACM/IEEE 7th Symposium on Machine Learning for CAD (MLCAD)},
  pages     = {1--7},
  year      = {2025},
  doi       = {10.1109/MLCAD65511.2025.11189059}
}

@inproceedings{sina2026,
  title     = {{SINA}: A Circuit Schematic Image-to-Netlist Generator Using
               Artificial Intelligence},
  author    = {Aldowaish, Saoud and Karumanchi, Yashwanth and Chiang, Kai-Chen and
               Noorzad, Soroosh and Fayazi, Morteza},
  booktitle = {DATE},
  year      = {2026}
}

@inproceedings{gellm2026,
  title     = {{GE-LLM}: Graph-Enhanced Large Language Models for Efficient
               Transistor-Level Circuit Simulation},
  author    = {Wang, Chao and Niu, Dan and Dong, Yichao and Zhang, Dekang and
               Sun, Changyin and Jin, Zhou},
  booktitle = {Design, Automation \& Test in Europe Conference (DATE)},
  pages     = {1--7},
  year      = {2026},
  doi       = {10.23919/DATE69613.2026.11539692}
}

@inproceedings{mmcircuiteval2025,
  title     = {{MMCircuitEval}: A Comprehensive Multimodal Circuit-Focused
               Benchmark for Evaluating {LLMs}},
  author    = {Zhao, Chenchen and Shi, Zhengyuan and Wen, Xiangyu and
               Liu, Chengjie and Liu, Yi and Zhou, Yunhao and Zhao, Yuxiang and
               Feng, Hefei and Zhu, Yinan and Wan, Gwok-Waa and Cheng, Xin and
               Chen, Weiyu and Fu, Yongqi and Chen, Chujie and Xue, Chenhao and
               Wang, Ying and Lin, Yibo and Yang, Jun and Xu, Ning and
               Wang, Xi and Xu, Qiang},
  booktitle = {ICCAD},
  year      = {2025}
}

@inproceedings{verilogeval2023,
  title     = {{VerilogEval}: Evaluating Large Language Models for {Verilog}
               Code Generation},
  author    = {Liu, Mingjie and Pinckney, Nathaniel and Khailany, Brucek and
               Ren, Haoxing},
  booktitle = {ICCAD},
  year      = {2023}
}

@inproceedings{thakur2023date,
  title     = {Benchmarking Large Language Models for Automated {Verilog} {RTL}
               Code Generation},
  author    = {Thakur, Shailja and Ahmad, Baleegh and Fan, Zhenxing and
               Pearce, Hammond and Tan, Benjamin and Karri, Ramesh and
               Dolan-Gavitt, Brendan and Garg, Siddharth},
  booktitle = {DATE},
  year      = {2023}
}

@inproceedings{deepgate2022,
  title     = {{DeepGate}: Learning Neural Representations of Logic Gates},
  author    = {Li, Min and Khan, Sadaf and Shi, Zhengyuan and Wang, Naixing and
               Yu, Huang and Xu, Qiang},
  booktitle = {DAC},
  year      = {2022}
}

@inproceedings{paragraph2020,
  title     = {{ParaGraph}: Layout Parasitics and Device Parameter Prediction
               using Graph Neural Networks},
  author    = {Ren, Haoxing and Kokai, George F. and Turner, Walker J. and
               Ku, Ting-Sheng},
  booktitle = {DAC},
  year      = {2020}
}

@inproceedings{chipalign2025,
  title     = {{ChipAlign}: Instruction Alignment in Large Language Models for
               Chip Design via Geodesic Interpolation},
  author    = {Deng, Chenhui and Bai, Yunsheng and Ren, Haoxing},
  booktitle = {DAC},
  year      = {2025}
}

@article{li2026sable,
  title   = {{SABLE}: An {NDA}-Safe Closed-Loop {LLM} Framework for Analog Circuit Optimization in Industrial {EDA} Flows},
  author  = {Li, Xunqi and Kim, Chris H.},
  journal = {arXiv preprint arXiv:2607.03701},
  year    = {2026}
}

\end{document}